\documentclass[reprint,
superscriptaddress,
amsmath,amssymb,aps,showkeys,showpacs,
twoside,final,secnumarabic,
nofootinbib]{revtex4-2}

\usepackage[paperwidth=205mm,paperheight=290mm,top=17mm,bottom=25mm,
inner=17mm,outer=17mm,
twoside]{geometry}

\usepackage{cmap} 
\usepackage[T1,T2A]{fontenc}
\usepackage[utf8]{inputenc}
\usepackage[russian,english]{babel}
\usepackage{color}
\usepackage{graphicx}
\usepackage{dcolumn}
\usepackage{bm} 
\usepackage[unicode=true,colorlinks=true,linkcolor=magenta, urlcolor=blue, citecolor = blue,breaklinks]{hyperref}
\usepackage{multirow}
\usepackage{url}
\usepackage{breakurl}
\DeclareGraphicsExtensions{.eps}

\newcount\issue
\newcount\Vol
\newcount\numb
\usepackage{fancyhdr} 
\def\Vol{\textbf{81}}
\def\numb{x}
\newcommand{\bea}{\begin{eqnarray}}
\newcommand{\eea}{\end{eqnarray}}

\newcommand{\be}{\begin{equation}}
\newcommand{\ee}{\end{equation}}

\newcommand{\R}{ {\mathbb R} }

\newcommand{\p}{\partial}

\begin{document}

\title{
Photon sphere and shadow for a dyon-like black hole} 

\def\addressa{Peoples' Friendship University of Russia (RUDN University), 
             ul. Miklukho-Maklaya 6, Moscow, 117198, Russia }
\def\addressb{SRCAM Rostest,
           ul. Ozyornaya  46, Moscow, 119361, Russia }
\def\addressc{Al-Farabi Kazakh National University,  Al-Farabi avenue, 71, Almaty 050040, Kazakhstan}

\author{\firstname{V.D.}~\surname{Ivashchuk}}
\email[E-mail: ]{ivashchuk@mail.ru }
\affiliation{\addressa}
\affiliation{\addressb}
\author{\firstname{G.A.}~\surname{Takey}}
\affiliation{\addressc}
 \author{\firstname{U.S.}~\surname{Kayumov}}
\affiliation{\addressc}


\begin{abstract}
 We present a non-extreme dyonic-like dilatonic charged black hole solution in a 4D gravitational model featuring $n > 1$ scalar and two Abelian vector fields, coupled via exponential terms involving two dilatonic coupling vectors. The solution is characterized by a dimensionless parameter $a$ ($0 < a < 2$), a function of these coupling vectors. The paper analyzes null and timelike circular geodesics, crucial for astrophysics, and eikonal approximation quasinormal modes of test fields. We report the black hole shadow angle and critical impact parameter, and consider a generalization to $n = +\infty$.

\end{abstract}

\par
\keywords{black hole,  dyon, geodesics, photon sphere, circular orbits   \\[5pt]}

\maketitle
\thispagestyle{fancy}


\section{Introduction}\label{intro}

Evidence for a supermassive black hole in our galactic center \cite{Ghez} first ignited interest in these cosmic objects. This interest has since been powerfully reinforced by the recent discovery of gravitational waves from black hole mergers \cite{Abbott}. As a result, many current investigations now delve into black holes within modified gravity theories, a domain thoroughly reviewed in \cite{Vagn}. In our work, we specifically examine a dilatonic scalar-tensor model containing $n$ scalar fields and two Abelian gauge fields.

Our current work extends prior investigations \cite{BBIM,MBI,BTIMNU,IKMN} into dilatonic dyonic and dyon-like black hole solutions. While contributing to the broad field of spherically symmetric solutions, this paper specifically analyzes an enhanced formulation of a dyon-like dilatonic black hole solution first presented in \cite{MBI}. We then explore the trajectories of null and timelike geodesics within this black hole (BH) spacetime. The black hole solution originates from a gravitational framework incorporating metric with more than one ($n>1$) real scalar fields alongside two Abelian gauge fields.

\section{\label{sec:level1} Dyonic-like black hole solution}

The action of a model incorporating $n$ scalar fields, two 2-forms, and dilatonic coupling vectors is described by
\begin{eqnarray} 
 S=  \int d^4 x \sqrt{|g|}\biggl\{ R[g] -
  g^{\mu \nu} \p_{\mu} \vec{\varphi}  \p_{\nu} \vec{\varphi}
 \qquad \qquad  \label{i.1}   \\
 - \frac{1}{2} e^{2 \vec{\lambda}_1 \vec{\varphi}} F^{(1)}_{\mu \nu} F^{(1)\mu \nu }
 - \frac{1}{2} e^{2 \vec{\lambda}_2 \vec{\varphi}} F^{(2)}_{\mu \nu} F^{(2) \mu \nu}
 \biggr\},\quad \nonumber 
\end{eqnarray} 
where $g= g_{\mu \nu}(x)dx^{\mu} \otimes dx^{\nu}$ is the metric,  $|g| =   |\det (g_{\mu \nu})|$,
 $\vec{\varphi} =  (\varphi^1, \dots \varphi^n)$ is the vector (set) of $n > 1$ scalar fields belonging to $\R^n$,  
 $F^{(s)} = dA^{(s)}  =  \frac{1}{2} F^{(s)}_{\mu \nu} dx^{\mu} \wedge dx^{\nu}$ is the $2$-form with 
 $A^{(s)} = A^{(s)}_{\mu} dx^{\mu}$, $s =1,2$; $G$ is the gravitational constant, 
 $\vec{\lambda}_1 = (\lambda_{1i}) \neq \vec{0}$,  $\vec{\lambda}_2 = (\lambda_{2i}) \neq \vec{0}$ are 
 the dilatonic coupling  vectors belonging  $\R^n$,   which obey 
$\vec{\lambda}_1 \neq  - \vec{\lambda}_2 $, 
and $R[g]$ is the Ricci scalar. Here, and in what follows, we set $G =c =1$.

We consider a  dyonic-like BH solution \cite{MBI} to the  field equations corresponding to the action (\ref{i.1}) which is defined on the (oriented) manifold  $\R \times(2\mu, + \infty)  \times S^2$ and has the following form 
\begin{eqnarray} \label{i4.9}
 ds^2 &=& H^{a}\biggl\{-H^{-2a} \left( 1 - \frac{2\mu}{R} \right) dt^2 \nonumber\\
  &\color{white}+& \quad\qquad\qquad +\frac{dR^2}{1 - \frac{2\mu}{R}} + R^2 d \Omega^2 \biggr\},
 \\  \label{i4.10}
 \varphi^i &=& \varphi^i_0 + \nu^i \ln H , 
\end{eqnarray}
$i = 1, \dots, n$; with the 2-form defined by

\begin{equation} \label{i4.10em}
 F^{(1)} = \frac{Q_1}{H^2 R^2} dt \wedge dR, \quad
 F^{(2)}  = Q_2 \sin \theta d \theta \wedge d \phi ,    
 \end{equation}
where $Q_1$ is the (color) electric charge and $Q_2$ is the (color) magnetic charge.  

Here  $\mu > 0$ and $d \Omega^2 = d \theta^2 + \sin^2 \theta d \phi^2$, where $0 < \theta < \pi$ and $0 < \phi < 2 \pi$. 
The moduli function is defined as
\begin{equation} \label{i4.7}
     H = 1 + \frac{P}{R}. 
 \end{equation}
   The parameter $P > 0$ obeys
\begin{equation} \label{i4.8a}
     P (P + 2 \mu) = \frac{1}{2} Q^2 ,
 \end{equation}
   or, equivalently
     $P= -\mu + \sqrt{\mu^2 + \frac{1}{2} Q^2}$.
Here $ \varphi_0 =(\varphi^i_0)$ is constant vector belonging to  $\R^n$. 

All the remaining parameters of the solution are defined as follows 

\begin{eqnarray} \label{i4.10a}
   a &=&  \frac{  ( \vec{\lambda}_1 + \vec{\lambda}_2 )^2}{ \Delta },
 \\  \label{i4.10n}
     \Delta &\equiv& \frac{1}{2}  (\vec{\lambda}_1 + \vec{\lambda}_2)^2 +
      \vec{\lambda}_1^2 \vec{\lambda}_2^2 - (\vec{\lambda}_1 \vec{\lambda}_2)^2,
\\ \label{i2.BB} 
\nu^i &=& \frac{ \lambda_{1i} \vec{\lambda}_2 ( \vec{\lambda}_1 + \vec{\lambda}_2 )
    - \lambda_{2i} \vec{\lambda}_1 ( \vec{\lambda}_1 + \vec{\lambda}_2 )}{ \Delta }, \qquad
 \end{eqnarray}
$i = 1,\dots, n$ and
 \begin{equation} \label{i4.8c}
    Q_1^2  = \frac{ \vec{\lambda}_{2}( \vec{\lambda}_1 + \vec{\lambda}_2 )}{2 N_1 \Delta } Q^2 , \quad
    Q_2^2  = \frac{ \vec{\lambda}_{1}( \vec{\lambda}_1 + \vec{\lambda}_2 )}{2 N_2 \Delta } Q^2 , 
 \end{equation}
where $N_s = e^{2 \vec{\lambda}_s \vec{\varphi_0}}$, $s = 1,2$.

Here, the following additional constraints on dilatonic coupling  vectors are imposed      
    \begin{equation} \label{i4.8bdd}
        \vec{\lambda}_{1}( \vec{\lambda}_1 + \vec{\lambda}_2 ) > 0,  \qquad 
         \vec{\lambda}_{2}( \vec{\lambda}_1 + \vec{\lambda}_2 ) > 0. 
     \end{equation}
 
It can be readily verified that  $\Delta > 0$, is valid for   $\vec{\lambda}_1 \neq -  \vec{\lambda}_2$.
For non-collinear vectors  $\vec{\lambda}_1$ and $\vec{\lambda}_2$ we find  $0 < a < 2$, 
and for collinear ones we get $a = 2$.

The gravitational mass is given by a relation where parameters  $\mu$, $a$ and $P$ are used  ~\cite{MBI},:
\begin{equation} \label{i.18bb}
     M = \mu + \frac{a}{2} P.
\end{equation}
The mass $M$ and charge $Q$ obeys 
the inequality ~\cite{MBI}
\begin{equation} \label{i.18QM}
     \frac{Q^2}{M^2} < \frac{8}{a^2}. 
 \end{equation}
 We note that the special case of this solution for $n = 2 $ and $\varphi^i_0 = 0$
was obtained in \cite{BBIM,MBI}. 
For the case $a=0$ we get the Schwarzschild metric and for $a=2$  we obtain the Reissner--Nordstr\"{o}m  one. 


\section{\label{sec:level1} Geodesic solutions}

The geodesic equations for a given metric  are equivalent to the Euler-Lagrange equations for the Lagrangian:
\be \label{eq:Lag}
    \mathcal{L} = \frac{1}{2}  g_{\alpha \beta}(x) \dot{x}^{\alpha}\dot{x}^{\beta},
\ee
Here $x^{\alpha} = x^{\alpha}(\tau)$ and $\dot{x}^{\alpha}=dx^{\alpha}/d\tau=u^{\alpha}$ is the 4-velocity vector,
$\alpha=0, 1, 2, 3$. 

Without loss of generality we put $\theta = \pi/2$. For the cyclic coordinates $t$ (time) and $\phi$ (angle) we get  the integrals of motion
\be \label{eq:E_tilda}
    \tilde{E} = H^{-a}\left(1-\frac{2\mu}{R}\right)\dot{t},\quad
    \tilde{L} = H^a R^2 \dot{\phi},
\ee

The conserved energy for the Lagrangian ~\eqref{eq:Lag} reads  $\mathcal{L} = (-k/2)$, where without loss of generality
we put $k = 0, 1$ for  null and timelike geodesics, respectively. The energy integral of motion 
 can be presented as
\be \label{eq:EqForR}
    \dot{R}^2 + V^2 = \tilde{E}^2,
\ee
 by using the effective potential
\be \label{eq:effective_potential}
    V = \sqrt{H^{-2a}\left(1-\frac{2\mu}{R}\right)\left(H^a k + \frac{\tilde{L}^2}{R^2}\right)}.
\ee

The Lagrange equation  for the radial coordinate $R$ 
has the following form
  \be \label{eq:EqForRtrue}
   \ddot{R} + V \frac{\partial V}{\partial R} = 0.
\ee

For circular trajectory with $\dot{R} = 0$, the  equations  ~\eqref{eq:EqForRtrue}, 
 (\ref{eq:EqForR}) reads
\be \label{eq:EqForR0}
    \frac{\partial V}{\partial R }= 0, \quad V^2 = \tilde{E}^2.
\ee
For the null circular geodesics $(k=0)$ we get  for the radius
of photonic sphere \cite{MBI}
\bea 
  R = R_{0} \equiv \frac{1}{2} \Big[P(a-1)+3\mu \nonumber\\
   + \sqrt{(P(1-a)-3\mu)^2 - 4P\mu(2a-3)}\Big].\quad \label{eq:r_0}
\eea
The null circular geodesics are unstable, since 
$R_0$ is the point of maximum of the effective potential $V(R)$ \cite{MBI}.
These geodesics were used in Ref. \cite{MBI} for calculation of a spectrum 
of so-called quasi-normal modes in eikonal approximation.  

We now focus on circular timelike geodesics $(k=1)$.  
We obtain the restriction for the radius $R$  \cite{BTIMNU}
$R > R_{0}$ where the  radius of photonic sphere $R_0$ obeys $R_0 > 2 \mu$.

The innermost stable circular orbit (ISCO) is a crucial concept in the study of objects around BHs. 
It is particularly significant in the context of accretion disks, as it determines the inner 
edge of these spinning structures.

By using the relation 
\begin{equation}
\frac{\partial^2 V}{\partial R^2} = 0, 
 \label{d2VdR20}
\end{equation}
one can find a master equation for $x= x_{isco} = R_{isco}/(2 \mu)$: $F(x) = 0$, 
where $F(x)$ is quartic polynomial in $x$, see Appendix in Ref. \cite{BTIMNU} ($x_{isco} = x_{4}$). 
For $a = 2$ the quartic equation $F(x) = 0$ can be reduced to cubic one  \cite{PQR}.

In Ref. \cite{BTIMNU} we have obtained the following proposition.

{\bf Proposition.}
{\it The circular time-like geodesics for massive neutral point-like particles are described
 by arbitrary radius $R > R_0$, where $R_0$ is the radius of photonic sphere. The solutions with 
 $R > R_{isco} = x_{isco} 2 \mu$ are stable, while solutions with $ R_0 < R < R_{isco}$ are unstable.} 

{\bf BH shadow.} Let us consider the case $k = 0$. 
The black hole shadow angle $\vartheta_{sh}$ can be determined 
      using a well-established relation \cite{PTs}:
       \begin{equation} 
        \label{b.3}
       \sin\vartheta_{sh} = \frac{\hat{V}(R_{obs})}{\hat{V}(R_0)}.
      \end{equation}
      Here $\hat{V}(R)$ is reduced effective potential defined as 
      $\hat{V} = V/\tilde{L}^2$, $R_0$ is radius of photon sphere and
       $R_{obs} > R_0$ is radial coordinate of observer.  
            
        For sufficiently large values of the observer's radial coordinate ($R_{obs}$)
      satisfying $R_{obs} \gg P$ and $R_{obs} \gg \mu$, the shadow angle can be determined
      using the following asymptotic formula:
      \begin{equation} \label{b.5}
         \vartheta_{sh} = \frac{b_0}{R_{obs} } + O ( 1/R^2_{obs}), 
      \end{equation}
      as $R_{obs} \to + \infty$. Here  $b_0  = \frac{1}{\hat{V}(R_0)}$    
            is critical impact parameter \cite{PTs}.  
       For dyonic-like BH under consideration    we obtain
        \begin{equation} \label{b.7}
        b_{0} = R_0 \left(1 + \frac{P}{R_0} \right)^a \left(1-\frac{2\mu}{R_0}\right)^{-1/2}.
       \end{equation}
     It is obvious, that $ b_{0} > R_0$ for all $\mu > 0$ and $P > 0$.
     
    {\bf Case $n = \infty$.} The BH solution can be extended to the case $n = + \infty$. As example  
    we may choose the following dilatonic coupling vectors belonging to infinite-dimensional (Hilbert) space $l_2$:
    $\vec{\lambda}_1 = (1/2, 1/4, 1/8, 1/16, \dots)$, $\vec{\lambda}_2 = (1/4, - 1/2, 1/16, - 1/8, \dots)$. 
    We obtain : $\vec{\lambda}_1^2 = \vec{\lambda}_2^2 = 1/3$ and $\vec{\lambda}_1 \vec{\lambda}_2 = 0$. This implies
    $a = 3/2$. The corresponding solution to master equation $F(x) = 0$ for ISCO parameter was found in Ref. \cite{BSIU}.      
  
  {\bf Remark.} For the solution under consideration the electric and magnetic charges  ($Q_1$ and $Q_2$ )
  are not independent when  generic dilatonic coupling vectors obeying (\ref{i4.8bdd}) are considered. 
  It was shown in Ref. \cite{IKMN} that for a special choice of $\vec{\lambda}_i$ obeying 
      $\vec{\lambda}_1^2 = \vec{\lambda}_2^2 = \vec{\lambda}_1 \vec{\lambda}_2 = 1/2$  ($a =2$) there 
      exists a more general solution with $H^2$ in the metric  (\ref{i4.9})  replaced by $H_1 H_2$, 
      where $H_s = 1 + \frac{P_s}{R}$, $s = 1,2$. In this case the charges $Q_1$ and $Q_2$ are 
      independent and the radius of photon sphere $R_0$ obeys a cubic polynomial equation.

\section{\label{sec:level1} Conclusion}

In this paper, we have explored the generalized version of the solution for a dyonic-like dilatonic BH from Ref. \cite{MBI}. The solution deals with $n$ scalar fields and non-zero (identically) asymptotic values of scalar fields.  We have presented   circular geodesics for massive, neutral test particles and photons, corresponding to the metric parameters: $a$ ,  $\mu$ and $P$, which define the physical quantities: BH mass $M$ and the net charge $Q$. 
We have found  BH shadow angle and  critical impact parameter.  A possible generalization to $n = + \infty$ case (e.g. corresponding to $a = 3/2$) is pointed out.

\section*{FUNDING}
For VI the research was funded by RUDN University, scientific project number FSSF-2023-0003.

\section*{CONFLICT OF INTEREST}
The authors declare that they have no conflicts of interest.

\end{document}